\documentclass[aps,prb,reprint,superscriptaddress,nofootinbib,floatfix,longbibliography]{revtex4-2}

\usepackage{amsmath,amssymb,bm}
\usepackage{graphicx}
\usepackage{booktabs}
\graphicspath{{figures/}}
\usepackage{hyperref}
\hypersetup{hidelinks,
 pdftitle={Distinguishing magnetic and scalar modulations in layered d-wave altermagnets},
 pdfauthor={Sahar Izadi Vishkayi, Carmine Autieri, and Meysam Bagheri Tagani}}
\usepackage{microtype}
\usepackage{orcidlink}

\newcommand{\rb}{RbV$_2$Se$_2$O}
\newcommand{\kv}{KV$_2$Se$_2$O}
\newcommand{\vv}{V$_2$Se$_2$O}
\newcommand{\qq}{\mathbf q}
\newcommand{\rr}{\mathbf r}
\newcommand{\kk}{\mathbf k}

\newcommand{\re}{\operatorname{Re}}

\begin{document}
\lefthyphenmin=2\relax
\righthyphenmin=3\relax
\renewcommand{\bibfont}{\footnotesize}
\setlength{\textfloatsep}{12pt plus 2pt minus 2pt}
\setlength{\dbltextfloatsep}{12pt plus 2pt minus 2pt}

\title{Distinguishing magnetic and scalar modulations in layered d-wave altermagnets}

\author{Meysam Bagheri Tagani\orcidlink{0000-0001-7065-3195}}
\email{mtagani@magtop.ifpan.edu.pl}
\affiliation{Department of Physics, University of Guilan, P. O. Box 41335-1914, Rasht, Iran}

\affiliation{International Research Centre MagTop, Institute of Physics, Polish Academy of Sciences, Aleja Lotnik\'ow 32/46, PL-02668 Warsaw, Poland}

\author{Carmine Autieri\orcidlink{0000-0002-5008-8165}}
\email{autieri@magtop.ifpan.edu.pl}
\affiliation{International Research Centre MagTop, Institute of Physics, Polish Academy of Sciences, Aleja Lotnik\'ow 32/46, PL-02668 Warsaw, Poland}

\author{Sahar Izadi Vishkayi\orcidlink{0000-0002-0314-1007}}
\affiliation{International Research Centre MagTop, Institute of Physics, Polish Academy of Sciences, Aleja Lotnik\'ow 32/46, PL-02668 Warsaw, Poland}

\date{\today}
\begin{abstract}
In \rb{}, spin contrast repeats over twice the distance between neighboring topographic stripes. Does this ratio identify a magnetic origin of the stripes? For independent spin sectors, we show that a longitudinal spin field and a scalar potential of equal strength produce identical second harmonics in the electron density. At the fundamental wave vector, however, the two fields interchange the spin and charge amplitudes. In weak fields the larger fundamental amplitude identifies the stronger coupling when both spin populations respond. In four-band models of \rb{} and \kv{}, competition between folded bands can shift the maxima of the induced density harmonic from the nodes to the extrema of the spin modulation. A local spin shift alone can also generate a second harmonic in the tunneling spectrum. For two equivalent defect resonances, the third harmonic of the difference between their reciprocal spectra reveals an additional scalar shift.
\end{abstract}

\maketitle

\section{Introduction}

In a collinear altermagnet the magnetic moments compensate within a unit cell, yet the bands can split according to spin even without spin--orbit coupling (SOC)~\cite{giantsplit,smejkal2022,landscape,jungreview}. In a tetragonal $d$-wave altermagnet the states that propagate most easily along $x$ and $y$ can have opposite spin polarizations. This anisotropy underlies proposals for electrical spin separation and tunneling magnetoresistance~\cite{spinsplitter,magtores}. It also raises a question for local probes. If an electrostatic potential varies along $x$, do both spin populations accumulate equally at its minima?

Photoemission has resolved the directional dependence of the splitting in MnTe~\cite{krem,leemn} and CrSb~\cite{reimers,ding,yangcr}. Symmetry relates the responses along equivalent axes~\cite{landauam,schiff}, while the magnitude of the splitting depends on the orbitals and their hopping paths~\cite{roig,autorb,vila}. In particular, Autieri \textit{et al.}~\cite{autorb} showed that the splitting can be orbital selective. SOC further changes the momentum dependence of the spin projections~\cite{autsoc}.

The layered vanadium oxychalcogenides provide a direct way to compare the two directions~\cite{ma,chengreview}. In \kv{}, Jiang \textit{et al.}~\cite{jiang} observed $d$-wave spin splitting and band folding that mainly affects the quasi-one-dimensional sheets of the Fermi surface. In the related tellurides, opposite spins occupy symmetry-related valleys~\cite{zhang,huvalley}. Neutron diffraction probes the bulk magnetic structure of \kv{}~\cite{neutron}, whereas scanning tunneling microscopy (STM) probes the exposed layer. Different stacking arrangements can produce similar spin textures within a layer~\cite{gu}.

Using the helical edge states of $\alpha$-Bi$_4$Br$_4$ as a probe of \kv{}, Wang \textit{et al.}~\cite{wang2026} observed a bias dependence of the relative intensities of two perpendicular quasiparticle interference patterns. Yang \textit{et al.}~\cite{yangexp} resolved a reversal of this anisotropy with a SmB$_6$ nanowire tip. In CsV$_2$Se$_2$O the preferred direction of the electronic pattern rotates by $90^\circ$ between neighboring lines of spin defects~\cite{fu}.

In \rb{}, Mu \textit{et al.}~\cite{mu2026} imaged the same area at the same bias with opposite tip polarizations. Neighboring stripes looked similar in topography, but the spin contrast reversed and the dominant scattering direction rotated by $90^\circ$. The topographic pattern repeated after about 6~nm and the spin pattern after about 12~nm. The authors attributed the alternating contrast to a stripe spin-density wave. Which feature of these stripes can distinguish a magnetic perturbation from a scalar one?

The square of a collinear spin modulation at wave vector $\qq$ contains a component at $2\qq$ that can couple to the charge density~\cite{zachar}. X-ray scattering in chromium and real-space imaging on Cr(001) illustrate this relation~\cite{hill,cr}. Studies of stripes in cuprates and nickelates also point to the importance of the onset temperatures~\cite{tranquada,woch,kivelson}. For example, charge order in oxygen-doped La$_2$NiO$_4$ persists above the onset of magnetic order~\cite{woch}.

In an altermagnet a scalar potential can itself induce spin contrast, as found near impurities~\cite{sukhachov2024,chen2024,gondolf2025}. Yuan \textit{et al.}~\cite{yuan} calculated the linear spin response to a periodic scalar potential in a $d$-wave state. In a theory for \kv{}, Yang \textit{et al.}~\cite{yang2026} found that the two spin sectors can order at a common wave vector. Their relative phase selects a charge, spin, or mixed density wave.

Interpreting the measured contrast requires a further step. The tunneling signal depends on the tip and bias~\cite{tersoff1985,wort,wiesen} as well as the scattering channels~\cite{peter,hong2026}. In monolayer \vv{}, even the geometry of a defect can change the spin texture~\cite{gong}. Measurements in layered magnets show that the contrast can change with magnetic field~\cite{candelora} or reverse with bias~\cite{yin2026}. A modulation of the spectral weight at one energy need not imply a comparable change in the occupied density.

Studies of Hall and optical responses have shown how avoided crossings~\cite{fakh,tagansoc}, a magnetic field~\cite{taganqah}, or loop currents~\cite{taganflux} change the contributions of different electronic states. In our work on optical spectroscopy, angular harmonics distinguish magnetic symmetries~\cite{taganrank}, and cancellations between transitions can reverse the circular response~\cite{optical}. Here we examine the spatial harmonics of a stripe. We first identify what the fundamental amplitudes reveal about the perturbation (Sec.~\ref{sec:fields}). Using the four-band models of Cheng \textit{et al.}~\cite{cheng2026}, we then ask where electrons accumulate within one spin period (Sec.~\ref{sec:bands}) and how to separate this redistribution from a shift of a tunneling resonance (Sec.~\ref{sec:phase}).

\section{Magnetic and scalar origins of spin contrast}
\label{sec:fields}

\subsection{Which harmonics distinguish the two fields?}

We write the full Hamiltonian as $H=H_0+H'$. Here $H_0$ describes the altermagnetic layer including band folding (Sec.~\ref{sec:bands}), and $H'$ is the static perturbation that produces the long-period stripe.

We take the spin axis along the ordered moments. In the cell at $\rr$, $\hat n_{\rr\sigma}$ counts electrons of spin $\sigma$. The sum $\hat n_{\rr}=\hat n_{\rr\uparrow}+\hat n_{\rr\downarrow}$ measures the electron number and the difference $\hat m_{\rr}=\hat n_{\rr\uparrow}-\hat n_{\rr\downarrow}$ measures the longitudinal spin in units of $\hbar/2$. We denote their expectation values by $n$ and $m$. Both count particles per original cell. Throughout, a positive charge-density amplitude denotes an excess of electrons at the chosen crest.

The wave vector $\qq$ is normal to the stripes. We write their phase as $u=\qq\cdot\rr+\phi$, where $\phi$ fixes the origin and $q=|\qq|$ sets the period $2\pi/q$. We consider a scalar potential of amplitude $V$ and a longitudinal spin field of amplitude $M$ at $\qq$. An independent scalar field at $2\qq$ has amplitude $C$ and phase $\delta$ relative to $2u$. All three amplitudes have units of energy. The perturbation is
\begin{equation}
 H'\!=\!-\!\sum_{\rr}\!\left[(V\hat n_{\rr}+M\hat m_{\rr})\cos u
 +C\hat n_{\rr}\cos(2u+\delta)\right].
 \label{eq:drive}
\end{equation}
At $u=0$, a positive $V$ lowers both spin energies. A positive $M$ lowers the up-spin energy and raises the down-spin energy equally. We set $C=0$ unless stated otherwise, so that any density harmonic at $2\qq$ is generated by the fundamental perturbation.

\begin{figure*}[t]
\centering\includegraphics[width=.91\textwidth]{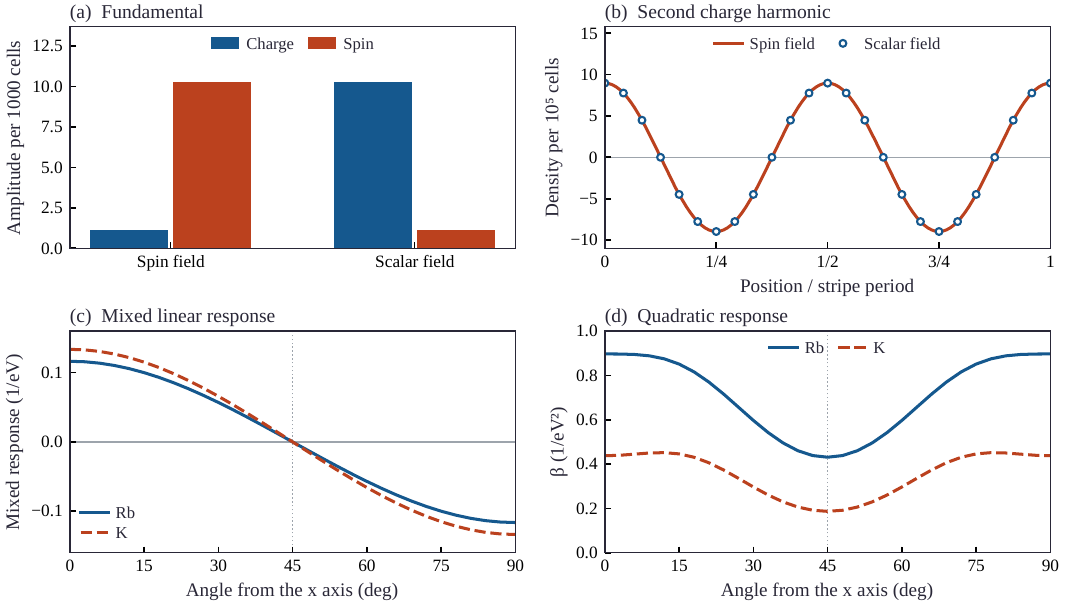}
\caption{Calculated spin and charge responses for the \rb{} (Rb) and \kv{} (K) dispersions of Ref.~\cite{cheng2026}. (a) Fundamental peak amplitudes in the Rb model for a spin or scalar perturbation of 10~meV. (b) The $2\qq$ components of the electron density coincide. The horizontal axis spans one spin period. (c) Charge response at $\qq$ per unit spin field and (d) charge response at $2\qq$ per squared spin field. The wave vector points along $x$ in (a,b) and rotates from $x$ to $y$ in (c,d). All panels use a period of 30 lattice constants, a folding matrix element of 50~meV, and spin-conserving bands.}
\label{fig:exchange}
\end{figure*}

For each spin $\sigma$, let $n_\sigma$ denote the mean occupation at $\rr$. Its signed cosine amplitude at $j\qq$ is $n_{\sigma,j}=2\langle n_\sigma\cos(ju)\rangle$, where the average covers a full period and $j>0$ labels distinct harmonics. The charge and spin amplitudes are $n_j=n_{\uparrow,j}+n_{\downarrow,j}$ and $m_j=n_{\uparrow,j}-n_{\downarrow,j}$. The fundamental ($j=1$) changes sign after half a period. The second harmonics $n_2$ and $m_2$ measure the components of electron number and spin difference that repeat after this translation.

To compare the two perturbations, we fix the peak energy shift of an up-spin electron to the same magnitude $F>0$. Superscripts $(V)$ and $(M)$ denote the scalar case $(V,M)=(F,0)$ and the magnetic case $(V,M)=(0,F)$, respectively. Up-spin electrons see the same potential in both cases. Down-spin electrons see opposite potentials, related by $u\to u+\pi$. For independent spin sectors this gives
\begin{equation}
 n^{(M)}_{\uparrow,j}=n^{(V)}_{\uparrow,j},\qquad
 n^{(M)}_{\downarrow,j}=(-1)^j n^{(V)}_{\downarrow,j}.
 \label{eq:parity}
\end{equation}
Adding and subtracting the two spin populations gives
\begin{align}
 (n_j,m_j)^{(M)}&=(m_j,n_j)^{(V)},&& j\ {\rm odd},\nonumber\\
 (n_j,m_j)^{(M)}&=(n_j,m_j)^{(V)},&& j\ {\rm even}.
 \label{eq:swap}
\end{align}
This interchange holds at any field strength when a translation of the unperturbed layer advances $u$ by $\pi$ (Sec.~S1 of the Supplemental Material). For a general direction the same argument applies to harmonics of the imposed phase. Spin mixing or interactions between the two populations can change the result. For the fitted SOC parameters the two quadratic charge responses remain close (Sec.~S3).

In the Rb model of Fig.~\ref{fig:exchange}(a), $|m_1|$ is about nine times $|n_1|$ for the spin field. A scalar field reverses this ratio. The second charge harmonics coincide in both amplitude and phase [Fig.~\ref{fig:exchange}(b)]. Both perturbations act at $\qq$. A scalar field present only at $2\qq$ preserves the half-period translation and by itself cannot produce alternating contrast at $\qq$ in a state that retains this symmetry.

\subsection{What sets the relative amplitudes?}

How does each spin population contribute to the two periods? For a weak scalar field with $M=C=0$, let $L_\sigma$ be the slope of the fundamental response and $B_\sigma$ the quadratic coefficient of the second harmonic. For each conserved spin we define
\begin{equation}
 L_\sigma=\left.\frac{\partial n_{\sigma,1}^{(V)}}{\partial V}\right|_{0},
 \qquad B_\sigma=\left.\frac{1}{2}
 \frac{\partial^2 n_{\sigma,2}^{(V)}}{\partial V^2}\right|_{0}.
 \label{eq:LB}
\end{equation}
We take both derivatives at $V=0$ with fixed $\qq$, temperature, and chemical potential. The factor $1/2$ makes $B_\sigma$ the coefficient of $V^2$. Thus $L_\sigma$ and $B_\sigma$ have units of eV$^{-1}$ and eV$^{-2}$ per cell, respectively.

For a pure spin field, let $\chi_{ss}$ and $\chi_{cs}$ denote the linear spin and charge responses at $\qq$. The first index labels the density ($s$ for spin and $c$ for charge) and the second labels the field. We use $\beta$ for the quadratic charge response at $2\qq$. Equations~(\ref{eq:swap}) and (\ref{eq:LB}) give
\begin{align}
 m_1&=\chi_{ss}M+O(M^3),&\chi_{ss}&=L_\uparrow+L_\downarrow,\nonumber\\
 n_1&=\chi_{cs}M+O(M^3),&\chi_{cs}&=L_\uparrow-L_\downarrow,\nonumber\\
 n_2&=\beta M^2+O(M^4),&\beta&=B_\uparrow+B_\downarrow,\nonumber\\
 m_2&=(B_\uparrow-B_\downarrow)M^2+O(M^4).
 \label{eq:expansion}
\end{align}
The down-spin potential enters twice in the quadratic response, so its sign drops out. A second charge harmonic is possible even in a spin-degenerate electron gas~\cite{mikh}.

Since the Fermi function decreases with energy, each $L_\sigma$ is nonnegative (Sec.~S2)~\cite{kubo}. Hence $\chi_{ss}\geq|\chi_{cs}|$. For simultaneous weak fields at $\qq$ with $C=0$, the linear responses are $n_{\uparrow,1}=L_\uparrow(V+M)$ and $n_{\downarrow,1}=L_\downarrow(V-M)$. To leading order, therefore,
\begin{equation}
 |m_1|^2-|n_1|^2\simeq 4L_\uparrow L_\downarrow(M^2-V^2).
 \label{eq:contrast}
\end{equation}
When both sectors respond, $|m_1|>|n_1|$ indicates $|M|>|V|$, and the reverse inequality favors the scalar coupling. The densities must be calibrated in the same particle units. The factor of nine in Fig.~\ref{fig:exchange}(a) depends on the bands.

Exchanging $x$ and $y$ interchanges the spins in our $d$-wave bands. We have $L_\downarrow(q_x,q_y)=L_\uparrow(q_y,q_x)$, and the same relation holds for $B_\sigma$. Thus $\chi_{cs}$ changes sign while $\beta$ remains invariant. On a diagonal $\chi_{cs}=0$, so a spin field induces no linear charge response and a scalar field induces no linear spin response. Both give $m_2=0$ to quadratic order, while $n_2$ can remain finite [Figs.~\ref{fig:exchange}(c) and \ref{fig:exchange}(d)].

\section{Charge modulation induced by a spin stripe}
\label{sec:bands}

\subsection{Which perturbations can the model distinguish?}

For $H_0$ we use the single-layer tight-binding parameters of Cheng \textit{et al.}~\cite{cheng2026}. We refer to the \rb{} and \kv{} fits as Rb and K, respectively. The basis contains the spin-up $xz$ and $xy$ orbitals on V site $A$ and the spin-down $yz$ and $xy$ orbitals on V site $B$. The $xz$ and $yz$ states disperse mainly along perpendicular axes. SOC couples states on the two sites (Sec.~S1).

Define the sublattice sign $\eta_{AB}=+1$ on $A$ and $-1$ on $B$. The spin sign $s_z$ is $+1$ for spin up and $-1$ for spin down. In this basis $s_z=\eta_{AB}$ and $\eta_{AB}s_z=1$. An electrostatic potential of opposite sign on the two sites therefore acts exactly like $M$. A modulation of the staggered exchange, proportional to $\eta_{AB}s_z$, acts like $V$. Assigning a microscopic origin to either coupling requires information beyond the projected bands.

To model the selective folding seen in \kv{}~\cite{jiang}, we couple the directional orbitals at $\kk$ and $\kk+\mathbf K$. Here $\mathbf K=(\pi,\pi)/a$ with in-plane lattice constant $a$. The real matrix element $\Delta$ sets the mixing strength. At a crossing of the two bare directional bands it opens a gap $2|\Delta|$ in the absence of SOC. We vary $\Delta$ independently of the stripe fields. The surface topography of \rb{}~\cite{mu2026} does not determine this electronic matrix element.

We use $q_0=2\pi/(30a)$ to approximate the observed spin period of 12~nm~\cite{mu2026}. The scattering direction within a stripe can differ from $\qq$. Unless specified, we set the chemical potential $\mu$ to the reference energy of each fit and use the same thermal energy $k_BT=15$~meV for both compounds.

\subsection{Where do the electrons accumulate?}

The spin fundamental $m_1\cos u$ has extrema at $u=0,\pi$ and nodes at $u=\pi/2,3\pi/2$. At these positions $\cos 2u$ equals $+1$ and $-1$, respectively. Thus for $\beta>0$ the maxima of the second charge harmonic coincide with both spin extrema. For $\beta<0$ they lie at the nodes. This statement concerns the $2\qq$ component. The full density can be dominated by its fundamental, as in Fig.~\ref{fig:exchange}.

\begin{figure}[htbp]
\centering\includegraphics[width=.97\columnwidth]{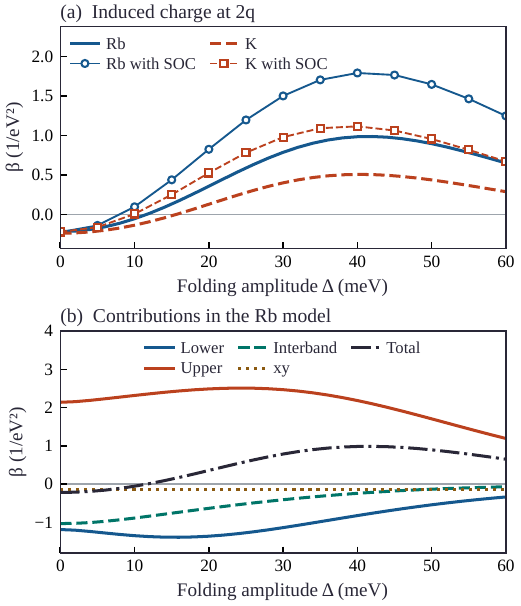}
\caption{Charge response $\beta=n_2/M^2$ in the weak-field limit at $\qq=q_0\hat x$. (a) The zero of $\beta$ marks a reversal of the second harmonic. Lines use the spin-conserving fits. Symbols use the relativistic fits, which also differ in their hopping parameters~\cite{cheng2026}. (b) Contributions from the lower and upper folded bands, processes involving both bands, and the $xy$ orbitals in the spin-conserving Rb model.}
\label{fig:bands}
\end{figure}

As $\Delta$ increases, the maxima move from the nodes to the extrema [Fig.~\ref{fig:bands}(a)]. The spin-conserving fits give reversals near 12~meV for Rb and 16~meV for K. The reversal persists at fixed filling and in both relativistic fits (Sec.~S3). For example, the two K fits give opposite signs of $\beta$ at $k_BT=5$~meV and $\Delta=50$~meV. Removing spin mixing from the relativistic fit leaves its sign positive. The difference in the fitted dispersions suffices to explain this change.

The origin of the reversal is easiest to see for two levels of the same energy $\epsilon$ relative to $\mu$. Opposite shifts $\pm M\cos u$ change their summed occupation by $f''(\epsilon)M^2\cos^2u$ to second order, where $f$ is the Fermi function. Its curvature is negative below $\mu$ and positive above it. Shifting spectral weight across $\mu$ can therefore reverse the charge response.

At finite $\qq$, two successive scattering events connect $\kk$, $\kk+\qq$, and $\kk+2\qq$. The curvature factor $f''/2$ for a single level becomes the second divided difference of $f$ at the three energies. In a multiband system the overlaps of the corresponding wave functions also enter (Sec.~S2). Folding changes both the energies and the overlaps. In Fig.~\ref{fig:bands}(b) the upper and lower branches contribute with opposite signs. Near the reversal, the positive contribution from the upper branch grows and the negative contribution involving both branches weakens. The $xy$ contribution is independent of $\Delta$ without SOC, but shifts the point of cancellation.

\begin{figure*}[t]
\centering\includegraphics[width=.91\textwidth]{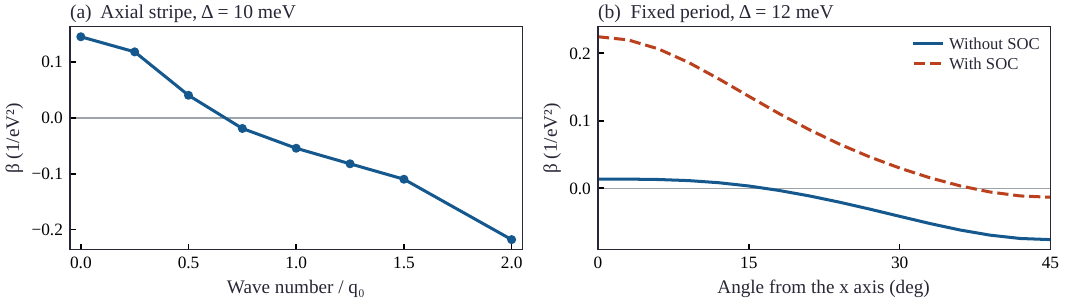}
\caption{Dependence of the second charge harmonic on the spin period and orientation in the Rb model. (a) For $\Delta=10$~meV without SOC, the long-wavelength limit (point at zero) and the response at $q_0$ have opposite signs. (b) At $\Delta=12$~meV and $q=q_0$ the wave vector rotates from a principal axis to the diagonal. Each curve crosses zero. Both values of $\Delta$ lie near the cancellation in Fig.~\ref{fig:bands}.}
\label{fig:direction}
\end{figure*}

\subsection{Period and orientation of the modulation}

Let $n_0(\mu)$ be the number of electrons per cell without a stripe. A slowly varying spin field shifts the local chemical potentials of the two conserved spin populations by opposite amounts. Expanding their occupations at fixed temperature gives
\begin{equation}
 \lim_{q\to0}\beta(\qq)=\frac14\frac{\partial^2 n_0}{\partial\mu^2}.
 \label{eq:local}
\end{equation}
One factor of $1/2$ comes from the Taylor expansion and the other from $\cos^2u=(1+\cos 2u)/2$. Even for a period of 30 lattice constants this limit can give the wrong sign [Fig.~\ref{fig:direction}(a)]. Near cancellation, the finite momentum transfer can move the density maxima by a quarter of the spin period.

At $q_0$ and $\Delta=12$~meV, both Rb fits give maxima at the spin extrema for an axial modulation and at the nodes for a diagonal one [Fig.~\ref{fig:direction}(b)]. Rotating from $x$ to $y$ leaves $\beta$ unchanged by symmetry. Comparing domains therefore requires the stripe orientation and an independent estimate of the folding strength.

\section{Phase and spectroscopic signatures}
\label{sec:phase}

\subsection{Can the charge modulation be secondary?}

To compare maps recorded with a common spatial origin, let $S_1$ and $N_2$ be the complex peak amplitudes of the spin and electron densities. Their contributions to $m(\rr)$ and $n(\rr)$ are $\re[S_1 e^{i\qq\cdot\rr}]$ and $\re[N_2 e^{2i\qq\cdot\rr}]$, respectively. For the aligned responses above, $S_1=m_1 e^{i\phi}$ and $N_2=n_2 e^{2i\phi}$. A change of origin advances the phase of $N_2$ twice as much as that of $S_1$. Multiplication by $(S_1^*)^2$ cancels this shift. For a weak, pure spin field and $S_1\ne0$, Eq.~(\ref{eq:expansion}) gives
\begin{equation}
 \frac{\re[N_2(S_1^*)^2]}{|S_1|^4}
 =\frac{\beta}{\chi_{ss}^2}+O(M^2).
 \label{eq:observable}
\end{equation}
A positive ratio places density maxima at spin extrema and a negative one at spin nodes, independent of the spin-axis convention. The normalization removes the leading dependence on the unknown field strength.

Within a single domain one can follow $|N_2|$ against $|S_1|^2$ through the onset of the stripe. If the spin field is the only source and the response coefficients vary slowly, the relation should be linear near onset. A finite charge harmonic above the onset of static spin order would require a contribution beyond this description. A common onset alone cannot identify the driving order (Sec.~S4). If $\beta$ changes sign, the induced amplitude should pass through a minimum as its phase changes by $\pi$.

An independent prediction follows from the electronic grand potential per cell $\Omega$. For an aligned scalar perturbation, $\partial\Omega/\partial C=-n_2/2$, since the spatial average of $\cos^2 2u$ is $1/2$. The leading term coupling the two fields therefore has the familiar stripe form~\cite{zachar}
\begin{equation}
 \Omega_{\rm cross}=-\tfrac12\beta M^2 C\cos\delta .
 \label{eq:omega}
\end{equation}
Keep the scalar field fixed at $C\cos 2u$. Define $\chi_{\cos}$ and $\chi_{\sin}$ as the slopes of the corresponding spin amplitudes with respect to a weak spin field proportional to $\cos u$ and $\sin u$, respectively. Shifting the spin modulation by a quarter period reverses the sign of the coupling. The two slopes obey
\begin{equation}
 \left.\frac{\partial(\chi_{\cos}-\chi_{\sin})}{\partial C}
 \right|_{C=0}=4\beta .
 \label{eq:reciprocal}
\end{equation}
Thus the same coefficient that locates the charge maxima selects which spin pattern responds more strongly. This measurement requires control of the relative phase in addition to spin sensitivity.

\begin{figure*}[t]
\centering\includegraphics[width=.91\textwidth]{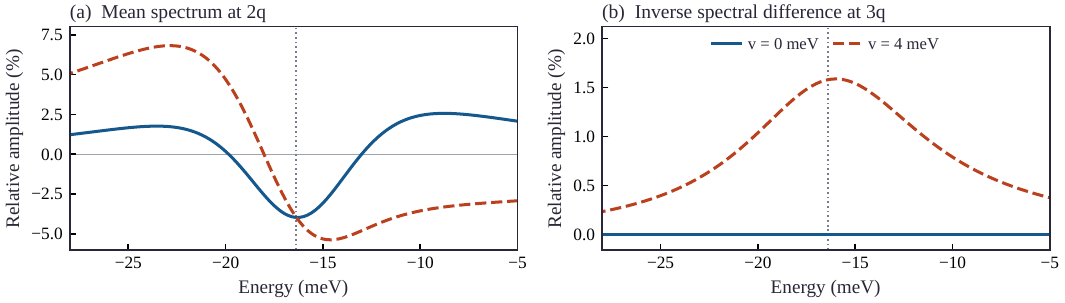}
\caption{Two equivalent defect resonances in the Rb model. (a) Signed second harmonic of the mean local density of states, normalized by its phase average. (b) Third harmonic $D_3$ of the half-difference of the reciprocal spectra, divided by their mean $J_0$. Both cases have a local spin shift $h=20$~meV. The dashed curve includes a scalar shift $v=4$~meV at $2\qq$. The vertical line marks $A(E)=0$. These are model spectra, calculated independently of the measured impurity spectra~\cite{mu2026}.}
\label{fig:resonance}
\end{figure*}

\subsection{What does a tunneling spectrum measure?}

An occupied density includes contributions from all occupied energies. A conductance map at a given bias samples a much narrower energy range, weighted by tunneling matrix elements~\cite{tersoff1985,wort,mandi}. In the related telluride, distinct modulations reverse contrast at different biases~\cite{yin2026}. Similar apparent heights of neighboring stripes in \rb{}~\cite{mu2026} therefore leave open the possibility of a charge fundamental.

Consider two symmetry-related defect channels $s=\pm1$, such as the directional orbitals on equivalent defects on opposite V sublattices (Sec.~S5). We assume one resonance per channel and a common retarded local Green function $G_0(E)$ before the stripe is applied. Write $G_0^{-1}(E)=A(E)+iB(E)$, where $A$ measures the detuning and $B>0$ sets the broadening. Both have units of energy. Let $h$ and $v$ be the local energy shifts due to a spin field at $\qq$ and an aligned scalar field at $2\qq$. Their magnitudes can differ from $M$ and $C$ in Eq.~(\ref{eq:drive}). The local density of states per channel, in eV$^{-1}$, is~\cite{economou2006}
\begin{equation}
 \rho_s(E,u)=\frac{B/\pi}{[A+s h\cos u+v\cos 2u]^2+B^2}.
 \label{eq:spectrum}
\end{equation}
At $A=0$ and $v=0$ the two spectra are identical, yet both vary as a function of $\cos^2u$. A spin shift alone therefore produces a second harmonic in the mean spectrum [Fig.~\ref{fig:resonance}(a)].

Taking the reciprocal of each spectrum removes the common resonant denominator. We denote the mean of the two reciprocals by $J=(\rho_+^{-1}+\rho_-^{-1})/2$ and their half-difference by $D$. Then
\begin{align}
 D&=\tfrac12(\rho_+^{-1}-\rho_-^{-1})\nonumber\\
  &=\frac{\pi h}{B}[(2A+v)\cos u+v\cos 3u].
 \label{eq:third}
\end{align}
Here $J_0$ is the phase average of $J$, while $J_2$ and $D_3$ are the coefficients of $\cos 2u$ and $\cos 3u$ in $J$ and $D$, respectively. A pure spin shift gives $D_3=0$ at every bias. At $A=0$ in Fig.~\ref{fig:resonance}, adding a 4~meV scalar shift changes the normalized second harmonic of the mean spectrum only from $-3.96\%$ to $-3.91\%$, while $D_3/J_0$ rises from zero to $1.58\%$. At this crossing $D_3/(2J_2)=v/h$ for aligned fields and $h\ne0$.

This comparison requires separately resolved channels with a common linewidth and a phase-independent host. With partial tip polarization, one must reconstruct the channel spectra before taking their reciprocals (Sec.~S5). For a perturbation extending over several sites, the neighboring spectral weight provides additional information. In Fig.~S2, onsite and bond perturbations with identical peak displacements change the neighboring weight in opposite directions.

\section{Conclusions}

The periods in \rb{} are compatible with a charge harmonic induced by a spin stripe. For weak fields and independent spin sectors, comparing the fundamental spin and charge amplitudes identifies the stronger coupling. A sublattice potential can still mimic a spin field in the projected bands.

In both \rb{} and \kv{}, band folding can shift the maxima of the second charge harmonic by a quarter of the spin period. Following its phase and amplitude through the onset of the stripe tests whether the charge modulation is secondary. At a defect, the third harmonic of the reciprocal spectra tests for an additional scalar shift when the two resonance channels are equivalent.

\vspace{1cm}
\section*{Acknowledgments}
M.B.T. acknowledges support from the Polish National Agency for Academic Exchange (NAWA) under the ULAM program, project BPN/ULM/2025/1/00156/U/00001.
This research was supported by the "MagTop" project (FENG.02.01-IP.05-0028/23) carried out within the "International Research Agendas" programme of the Foundation for Polish Science, co-financed by the
European Union under the European Funds for Smart Economy 2021-2027 (FENG). C. A. was supported by the Polish National Agency for Academic Exchange (NAWA) under the Bekker Programme, grant no. BPN/BEK/2025/1/00244/DEC/1. M.~Bagheri Tagani acknowledges OpenAI for granting access to ChatGPT through the ChatGPT for Academic Researchers program. ChatGPT was used for parts of the Python coding and for language editing.

\bibliography{references}

\end{document}